\documentclass[11pt]{article}
\usepackage{mydef2col}
\usepackage{markArticle}
\usepackage{graphicx}

\title{Nonlinear range accruals under time-dependent local volatility}

\shorttitle{Nonlinear RA under time-dependent local volatility}

\author{
    \authorstyle{ Andrey Itkin}
    \newline \newline
    \institution{FRE Department, Tandon School of Engineering, New York University, email: \url{aitkin@nyu.edu}} \\
}

\graphicspath{{figs/}}

\date{\vspace{-2.\baselineskip}\today}

\begin{document}

\maketitle

\lettrineabstract{We develop a spectral method for pricing nonlinear range accruals under local volatility that is piecewise constant in price and time. The method computes the Fourier transform of accrued time using eigenfunctions of the diffusion operator, supplemented by functions that account for derivative discontinuities at the corridor edges. Matrix exponentials propagate the solution within each time interval, while changes of basis connect successive intervals. Fourier inversion gives prices for contracts whose accrued payments are either forfeited or retained after a barrier hit. Probability masses at zero and full accrual are evaluated separately. At matched accuracy, the method is faster than the two finite-difference solvers considered in our tests.}

%
%

\section{Introduction}

A linear range accrual pays in proportion to the time an underlying spends inside a prescribed corridor. Its value requires an expected occupation time. A Call on the accrued fraction, a digital accrual and a coupon subject to a cap or floor require more information about that random quantity. This distinction becomes material when volatility changes during the accrual period. The terminal distribution of the underlying does not determine how long its path has spent in the corridor.

We consider a local volatility specified on a grid of price layers and time intervals. The coefficients are constant on each tile, while the price process and its transition law remain continuous in space. Such a specification permits a direct representation of changing volatility levels and skew. For each interval, the layered diffusion has real eigenvalues and piecewise trigonometric eigenfunctions. The construction of these eigenfunctions is developed in the companion paper, \cite{ItkinMuravey2026} (see also \cite{ItkinLiptonMuraveyMulti}). Here they are used to calculate the distribution of accrued time across several intervals.

Occupation-dependent killing is classical. Step options apply exponential penalties determined by occupation time, \cite{Linetsky1999}, and the Feynman--Kac formula relates these penalties to additive functionals of a Markov process, \cite{FitzsimmonsPitman1999}. Spectral representations have also been developed for occupation-time derivatives under solvable diffusion models, \cite{CampolietiMakarovWouterloot2013}. Our starting point is this established representation. The present construction concerns its numerical propagation through a sequence of different layered diffusion operators.

The companion paper obtains the accrual distribution within one interval and connects ordinary transition operators across intervals. Directly extending its real eigenvalue calculation to a Fourier occupation transform would introduce a complex operator that is not self-adjoint. Instead, we retain the real eigenfunctions of the diffusion without occupation-dependent killing. Multiplication by the corridor indicator becomes a real symmetric matrix in that basis. The resulting complex matrix exponential propagates the transform through one interval, and the existing change-of-basis construction connects adjacent intervals.

This representation avoids a grid in accumulated occupation. It does introduce a dense matrix whose dimension is the number of retained basis functions. The fixed-size tridiagonal system used to construct the underlying spectral data is therefore distinct from the matrix exponentiated for each Fourier frequency. We keep this distinction explicit in the complexity discussion and in the benchmarks.

The corridor indicator also makes the transformed solution less regular at the corridor edges than the eigenfunctions, so a basis of eigenfunctions alone converges only algebraically. We add to the basis of each time interval six explicit piecewise polynomials, which we call edge functions, that carry the missing derivative jumps, in the spirit of singular trial functions, \cite{StrangFix1973}.

The main contribution is a spectral construction of the full accrual distribution across multiple volatility intervals, enabling the pricing of nonlinear range accruals under tiled local volatility without introducing an additional state variable. The construction combines propagation in real diffusion eigenbases with explicit corrections for irregularities at the corridor edges. It covers both accrual forfeited at knock-out and accrual retained after exit, including the endpoint probability masses under each convention. Computable residuals account for both diffusion and occupation terms and provide diagnostics for the spatial approximation. Once computed, the occupation-time transform can be reused to price Calls, digital accruals and capped or floored coupons. Comparisons with finite-difference (FD) solvers for both the transformed equation and the augmented state space quantify the accuracy and computational cost of this approach and demonstrate its advantage.

The construction and numerical stability of the edge functions, the Krylov approximation, the FD comparators, and the numerical error checks and additional results are detailed in \cref{app:edge,app:krylov,app:fd,app:results}, respectively.

\section{Model and payment conventions}\label{sec:model}

Let $ B_- < B_+ $ be absorbing barriers and $ D = (B_-, B_+) $ the bounded price interval between them. The fixed breakpoints $B_- = Y_0 < Y_1 < \cdots < Y_N = B_+$ define $ N $ price layers, indexed by $ i = 1,\ldots,N $. For maturity $ T > 0 $, the partition $0 = t_0 < t_1 < \cdots < t_K = T$ defines $ K $ time buckets, indexed by $ k = 1,\ldots,K $. We call $ (t_{k-1}, t_k] $ a bucket and write $ \Delta t_k = t_k - t_{k-1} $. Let $ S_t $ denote the underlying price, $ S_* \in D $ its initial value, and $ W_t $ a standard Brownian motion under the pricing measure. We write $ \EE $ and $ \PP $ for expectation and probability under that measure, with a subscript specifying the initial price when needed. In a driftless pricing coordinate, with local volatility $ \varsigma (t,s) $ in price units at time $ t $ and price $ s $, the dynamics are
\begin{equation}\label{eq:model}
\mathrm d S_t = \varsigma (t, S_t) \, \mathrm d W_t,
\qquad S_0 = S_* \in D.
\end{equation}
For each layer and bucket, let $ \varsigma_{i,k} $ be its constant volatility level. Then
\begin{equation}\label{eq:tiles}
\varsigma (t, s) = \varsigma_{i,k}
\quad \text{for }s \in (Y_{i-1}, Y_i), \quad t \in (t_{k-1}, t_k].
\end{equation}
The driftless dynamics in \eqref{eq:model} are a modelling assumption. The underlying may be a spot price with zero cost of carry or a forward price of fixed maturity under deterministic interest rates and dividend yields. In the forward interpretation, the volatility breakpoints, barriers and corridor edges must be fixed in the forward coordinate. Spot-defined levels generally become time dependent under this transformation when the cost of carry is nonzero. The present construction permits changes in volatility between time buckets but retains fixed interfaces and contractual boundaries. Extensions to nonzero drift or moving interfaces and contractual boundaries remain for future work.

Assume constants $ \underline \varsigma $ and $ \overline \varsigma $ bound all tile volatilities as $ 0 < \underline \varsigma \le \varsigma_{i,k} \le \overline \varsigma < \infty $. The barriers are absorbing, and $\tau = \inf \{ t \ge 0: S_t \notin D \}$ is the first exit time. The interval is part of the contract in the main formulation. Using artificial boundaries instead requires a separate truncation estimate.

The corridor $ C = (C_-, C_+) \subseteq D $ has endpoints among the price breakpoints. With $ \ind_E $ denoting the indicator of an event or set $ E $, the stopped occupation time is $ A_T = \int_0^{T\wedge\tau} \ind_C (S_t) \dd t $, and the accrued fraction is $ \alpha_T = A_T / T \in [0, 1] $. Nondegeneracy makes the indicator values at individual endpoints irrelevant to occupation time. Monitoring is continuous throughout, while discretely monitored coupons require a separate observation-date construction.

For a constant discount rate $ r $ and a payoff function $ h $ on $ [0, 1] $, we consider two contracts paid at maturity:
\begin{equation}\label{eq:survprice}
V_{\mathrm s} [h] = e^{-rT} \EE [h (\alpha_T) \ind_{\{\tau>T\}}], \qquad
V_{\mathrm r} [h] = e^{-rT} \EE [h (\alpha_T)].
\end{equation}
The first forfeits the entire payment after a barrier hit. The second retains the stopped accrual, which is still paid at $ T $. These conventions do not describe an immediate rebate at exit. Deterministic discounting can be applied after computing the undiscounted expectations.

For an accrued fraction $ a \in [0,1] $, a strike $ K_A \in [0,1] $ and a cap $ c \in [0,1] $, the accrual Call, digital accrual and capped coupon have payoffs
\begin{equation}
h_{\mathrm{call}} (a) = (a - K_A)^+, \quad
h_{\mathrm{dig}} (a) = \ind_{\{a>K_A\}}, \quad
h_{\mathrm{cap}} (a) = \min (a, c).
\end{equation}
The strict inequality in the digital definition specifies its value at a possible probability mass. A floor is treated similarly, or through linear combinations of a linear accrual and an accrual Put.

Within bucket $ k $, the volatility $ \varsigma_k(s) = \varsigma(t,s) $, $ t \in (t_{k-1},t_k] $, gives the generator acting on a test function $ f $ as
\begin{equation}\label{eq:generator}
\calG_k f(s) = \tfrac12 \varsigma_k^2(s) f''(s).
\end{equation}
Its domain imposes zero values at $ B_\pm $ and continuity of $ f $ and $ f' $ at each interior price breakpoint. With speed measure $ m_k (\dd s) = \frac{2\,\dd s}{\varsigma_k^2(s)} $, the killed generator is self-adjoint in $ \mathcal H_k = L^2 (D, m_k) $, with energy form $ \int_D | f'(s) |^2 \dd s $ and a discrete, strictly negative spectrum. Its real eigenfunctions, also called modes, satisfy $ \calG_k e_n^{(k)} = - \mu_n^{(k)} e_n^{(k)} $, with $ 0 < \mu_1^{(k)} < \mu_2^{(k)} < \cdots $, and are normalized to be orthonormal in $ \mathcal H_k $. Every retained mode is included, whether or not it vanishes at interior interfaces.

\section{Occupation transforms across buckets}\label{sec:transform}

Let $ \iu $ denote the imaginary unit. For real frequency $ \xi $, define
\begin{equation}\label{eq:Xi}
\Xi (\xi) = \EE_{S_*} [e^{\iu \xi A_T} \ind_{\{\tau>T\}}].
\end{equation}
This is the Fourier transform of a subprobability measure. In particular, $\Xi (0) = \PP_{S_*} (\tau > T)$. Dividing by this survival probability gives the characteristic function conditional on survival. That normalization is not applied when pricing \eqref{eq:survprice}.

Multiplication by the corridor indicator defines the operator
\begin{equation}
(\PC f) (s) = \ind_C (s) f (s),
\end{equation}
which enters the bucket propagator
\begin{equation}\label{eq:Uk}
\calU_k(\xi) = \exp\{ \Delta t_k (\calG_k + \iu \xi \PC) \}.
\end{equation}
The imaginary potential is the Fourier version of a killing rate. For a real nonnegative occupation penalty $ q $, the corresponding term has the form $ - q \PC $. The barrier conditions remain homogeneous Dirichlet conditions.

\begin{proposition}[Exact bucket composition]\label{prop:compose} Let $ 1 $ denote the constant function equal to one on $ D $. Under \cref{eq:model,eq:tiles}, the survival transform is
\begin{equation}\label{eq:product}
\Xi (\xi) = [\calU_1 (\xi) \calU_2 (\xi) \cdots \calU_K (\xi) 1] (S_*).
\end{equation}
The rightmost operator acts first. More generally, replacing the terminal function $ 1 $ by a bounded function $ g $ gives
\begin{equation}\label{eq:joint}
[\calU_1 (\xi) \cdots \calU_K (\xi) g] (S_*) = \EE_{S_*} [e^{\iu\xi A_T} g (S_T) \ind_{\{\tau>T\}}].
\end{equation}
\end{proposition}

\begin{proof}
Within a bucket the Feynman--Kac formula represents the exponential occupation weight and the terminal function by \eqref{eq:Uk}. Occupation is additive across buckets, so its exponential weight is the product of the bucket weights. Condition successively on the price at $ t_{K-1}, t_{K-2}, \ldots, t_1 $. The Markov property gives the ordered composition \eqref{eq:joint}. Setting $ g = 1 $ proves \eqref{eq:product}.
\end{proof}

This identity retains the dependence between occupation in successive buckets through the intermediate price. Multiplying scalar characteristic functions of individual buckets would generally discard that dependence. The order of the operators also matters. A single Fourier variable is sufficient because it tracks the total occupation, rather than the vector of occupations in all buckets.

The operator product is exact for the tiled model. It introduces neither a time discretization within a bucket nor an approximation of the corridor indicator. Numerical approximation enters when each operator is represented in a finite spatial basis and when the final Fourier inversion is truncated.

\subsection{Accrual retained after exit}\label{sec:retained}

For a claim that retains earned accrual, define
\begin{equation}\label{eq:chi}
\chi (\xi) = \EE_{S_*} [e^{\iu\xi A_T}].
\end{equation}
This transform includes paths that have exited, and $ \chi (0) = 1 $. Let $ h (t, s; \xi) $ be the conditional transform of occupation accumulated from $ t $ until $ T $ or exit, starting alive at $ (t, s) $. Within bucket $ k $ it solves
\begin{equation}\label{eq:hPDE}
h_t + \calG_k h + \iu \xi \ind_C h = 0.
\end{equation}
Its terminal value is $ h (T, s; \xi) = 1 $. Its boundary values are also $ 1 $, because the future occupation is zero once the process exits:
\begin{equation}
h (t, B_\pm; \xi) = 1.
\end{equation}

Subtracting the constant boundary value gives $ v = h - 1 $, with zero terminal and boundary values and equation
\begin{equation}\label{eq:vPDE}
v_t + (\calG_k + \iu \xi \PC) v = - \iu \xi \ind_C.
\end{equation}
In backward elapsed time this becomes an inhomogeneous evolution with source $ \iu \xi \ind_C $. Thus the same homogeneous bucket operators can be used, with an additional source integral. The desired transform is $\chi (\xi) = 1 + v (0, S_*; \xi)$. This boundary-value distinction is necessary. The survival transform cannot be converted into the retained-accrual transform by adding a constant exit probability, since exited paths carry different accrued amounts.
\enlargethispage{\baselineskip}

\section{Spectral propagation and error control} \label{sec:spectral}

Retain the first $ M_k $ eigenfunctions in bucket $ k $. Multiplication by $ \ind_C $ makes the transformed solution less regular at the corridor edges than these eigenfunctions. Use the edge index $ c \in \{-,+\} $ and set $ y_c = C_c $ for an edge with $ B_- < y_c < B_+ $. For a terminal function $ g \in \mathcal H_k $ and elapsed time $ s > 0 $, let $ w (s) = e^{s (\calG_k + \iu \xi \PC)} g $. The spatial argument of $ w $ is suppressed, and primes on $ w $ denote derivatives with respect to price. Then $ w $ and $ (\calG_k + \iu \xi \PC) w $ belong to the domain of $ \calG_k + \iu \xi \PC $, so both are continuous with continuous first derivatives. Writing $ [ \cdot ] $ for the jump across $ y_c $ in the direction of increasing price, this gives
\begin{equation}\label{eq:jumps}
\left[ \tfrac12 \varsigma_k^2 w'' \right] = - \iu \xi \left[ \ind_C \right] w (y_c),
\qquad
\left[ \tfrac12 \varsigma_k^2 w''' \right] = - \iu \xi \left[ \ind_C \right] w' (y_c),
\end{equation}
The eigenfunctions satisfy \eqref{eq:jumps} with zero right sides, because each eigenpair $ (\mu,e) $ satisfies $ \tfrac12 \varsigma_k^2 e'' = - \mu e $ with a continuous right side. Expansions of $ w $ in eigenfunctions therefore converge only algebraically.

For every such edge and every $ p \in \{ 0, 1, 2 \} $ we define the edge function
\begin{equation}\label{eq:edgefn}
\psi_{c,p} (s) = \left( \frac{s - y_c}{C_+ - C_-} \right)^p \ind_{\{ s > y_c \}},
\qquad
\chi_{c,p}^{(k)} = - \calG_k^{-1} \psi_{c,p},
\end{equation}
where $ \calG_k^{-1} $ is the inverse with zero values at $ B_\pm $. Thus $ \chi_{c,0}^{(k)} (s) $ is the expected time spent above $ y_c $ before exit, starting from $ s $, when the coefficients of bucket $ k $ are held fixed. On each layer $ \chi_{c,p}^{(k)} $ is a polynomial of degree $ p + 2 $, obtained in closed form. The function with $ p = 0 $ carries the first jump in \eqref{eq:jumps}, the function with $ p = 1 $ carries the second, and $ p = 2 $ adds the next jump of the same hierarchy. All other interface conditions of the eigenfunctions hold.

The edge functions are orthogonalized against the retained eigenfunctions in $ \mathcal H_k $ and orthonormalized among themselves. The trial space $ V_k $ is spanned by the eigenfunctions and the orthonormalized edge functions. Write $ \bar M_k = \dim V_k $. With two edges inside $ D $, $ \bar M_k = M_k + 6 $. We write $ e_{M_k + 1}^{(k)}, \ldots, e_{\bar M_k}^{(k)} $ for the edge functions, so that $ e_1^{(k)}, \ldots, e_{\bar M_k}^{(k)} $ is an orthonormal basis of $ V_k $. For real-valued functions the energy form of $ \calG_k $ is $ a (f, g) = \int_D f' (s) \, g' (s) \dd s $, the same for every bucket. For complex functions we use its Hermitian extension, with conjugation in the first argument, as in the $ \mathcal H_k $ inner product. Since $ a (f, e_n^{(k)}) = \mu_n^{(k)} \langle f, e_n^{(k)} \rangle_{\mathcal H_k} $ for every $ f $ vanishing at $ B_\pm $, the energy matrix $(\Lambda_k)_{mn} = a (e_m^{(k)}, e_n^{(k)})$, for $ 1 \le m,n \le \bar M_k $, is block diagonal. Its first block is $ \diag (\mu_1^{(k)}, \ldots, \mu_{M_k}^{(k)}) $, and the second is a $ 6 \times 6 $ block for the edge functions.

\subsection{Galerkin recursion}\label{sec:galerkin}

Let $ P_k $ be the orthogonal projection onto $ V_k $ in $ \mathcal H_k $. For $ 1 \le m,n \le \bar M_k $, multiplication by the corridor indicator has matrix
\begin{equation}\label{eq:Cmatrix}
(C_k)_{mn} = \int_C e_m^{(k)} (s) e_n^{(k)} (s) \, m_k (\dd s).
\end{equation}
The Galerkin generator at frequency $ \xi $ is
\begin{equation}\label{eq:Hmatrix}
H_k (\xi) = - \Lambda_k + \iu \xi C_k.
\end{equation}
The entries of $ C_k $ are integrals of products of piecewise trigonometric and polynomial functions. We evaluate them, and all required inner products, by composite Gauss--Legendre quadrature on each layer, which is exact to rounding for these integrands.

For $ k = 1,\ldots,K-1 $, $ 1 \le m \le \bar M_k $ and $ 1 \le n \le \bar M_{k+1} $, the change-of-basis matrix from bucket $ k + 1 $ into bucket $ k $ is
\begin{equation}\label{eq:Rmatrix}
(R_k)_{mn} = \int_D e_m^{(k)} (s) e_n^{(k+1)} (s) \, m_k (\dd s).
\end{equation}
It has size $ \bar M_k $ by $ \bar M_{k+1} $ and need not be orthogonal, because both the basis and the inner product change. This is the transfer construction of the companion paper expressed in normalized eigenfunctions.

For the terminal function $ 1 $, let $ b_K $ be its projection coefficient vector, with components indexed by $ m = 1,\ldots,\bar M_K $:
\begin{equation}
(b_K)_m = \int_D e_m^{(K)} (s) \, m_K (\dd s).
\end{equation}
Let $ z_k (\xi) \in \mathbb C^{\bar M_k} $ be the coefficient vector of the projected survival transform at the beginning of bucket $ k $. The survival recursion is
\begin{equation} \label{eq:recursion}
z_K (\xi) = e^{\Delta t_KH_K(\xi)} b_K, \qquad
z_k (\xi) = e^{\Delta t_kH_k(\xi)} R_k z_{k+1} (\xi), \qquad k = K - 1, \ldots, 1.
\end{equation}
Using the subscript $ M $ to denote the collection of eigenfunction counts $ (M_1,\ldots,M_K) $, the approximation to \eqref{eq:Xi} is
\begin{equation}\label{eq:XiM}
\Xi_M (\xi) = \sum_{m=1}^{\bar M_1} (z_1 (\xi))_m e_m^{(1)} (S_*).
\end{equation}
Only the initial projection changes for a general terminal function $ g $ in \eqref{eq:joint}. At zero frequency, \eqref{eq:recursion} reduces to the ordinary bucket recursion for a double no-touch.

For retained accrual, $ z_k $ instead denotes the coefficient vector of $ v $ at the beginning of bucket $ k $. Introduce the corridor-source vector $ c_k $, with components indexed by $ m = 1,\ldots,\bar M_k $:
\begin{equation}
(c_k)_m = \int_C e_m^{(k)} (s) \, m_k (\dd s).
\end{equation}
Let $ y_K = 0 $ be the terminal coefficient vector for the last bucket and $ y_k = R_k z_{k+1} $ for $ k = K-1,\ldots,1 $. For each such initial vector, the source update is
\begin{equation}\label{eq:source}
z_k = e^{\Delta t_kH_k} y_k + \iu \xi \int_0^{\Delta t_k} e^{sH_k} c_k \dd s.
\end{equation}
Finally, $ \chi_M (\xi) = 1 + \sum_m (z_1)_m e_m^{(1)} (S_*) $. The integral in \eqref{eq:source} can be obtained without solving a linear system with $ H_k $ :
\begin{equation}\label{eq:augexp}
\begin{pmatrix}z_k \\ 1 \end{pmatrix}
= \exp \! \left[ \Delta t_k
\begin{pmatrix}
H_k & \iu \xi c_k \\
0 & 0
\end{pmatrix}
\right]
\begin{pmatrix}y_k \\ 1 \end{pmatrix}.
\end{equation}
This block form of the source integral is that of \cite{VanLoan1978}.

Write $ I $ for the identity of the required dimension, $ z^* $ for the conjugate transpose of a vector $ z $, and $ \norm{\cdot}_2 $ for the Euclidean vector norm or its induced matrix norm.

\begin{proposition}[Dissipation]\label{prop:stable}
For any $ z \in \mathbb C^{\bar M_k} $ and real $ \xi $, $ C_k $ is real symmetric and satisfies $ 0 \le C_k \le I $. Consequently,
\begin{equation}\label{eq:dissip}
\Rea (z^* H_k (\xi) z) = - z^* \Lambda_k z,
\end{equation}
and
\begin{equation}\label{eq:contract}
\norm{e^{sH_k(\xi)}}_2 \le e^{-\mu_1^{(k)}s},
\qquad s \ge 0.
\end{equation}
\end{proposition}

\begin{proof}
For $ f = \sum_n z_n e_n^{(k)} $, the quadratic form $ z^* C_k z $ equals $ \int_C | f |^2 \dd m_k $, which lies between zero and $ \norm{f}_{\mathcal H_k}^2 = z^* z $. The potential contribution in \eqref{eq:Hmatrix} is purely imaginary, and $ z^* \Lambda_k z = a (f, f) \ge \mu_1^{(k)} \norm{f}_{\mathcal H_k}^2 $ by the min--max principle, because every element of $ V_k $ vanishes at $ B_\pm $. Differentiating the squared norm of a solution of $ z ' = H_k z $ gives \eqref{eq:contract}.
\end{proof}

The same energy calculation holds for the full bucket operator. Complex occupation weighting therefore does not itself produce norm growth within a bucket. This does not imply positivity of a truncated reconstructed density, nor does it establish a frequency-independent approximation error.

For $ k = 1,\ldots,K-1 $, define
\begin{equation}
\gamma_k = \max_{1 \le i \le N} \frac{\varsigma_{i,k+1}} {\varsigma_{i,k}}.
\end{equation}
The speed measures satisfy $\norm{f}_{\mathcal H_k} \le \gamma_k \norm{f}_{\mathcal H_{k+1}}$. Orthogonal projection cannot increase the norm, so $ \norm{R_k}_2 \le \gamma_k $. Combining this fact with \eqref{eq:contract} bounds propagation through all buckets by the product of the bucket contraction factors and the norm-conversion factors. These factors reflect the chosen representation and can be conservative.
\enlargethispage{\baselineskip}

\subsection{A computable residual bound}\label{sec:residual}

A positive bucket length damps the diffusion eigenfunctions. However, multiplication by a discontinuous corridor indicator continually couples retained and omitted eigenfunctions. The diagonal truncation estimate for the diffusion alone therefore cannot simply be applied to $ H_k (\xi) $.

Fix a bucket of length $ \Delta = \Delta t_k $ and suppress its index on all bucket-dependent quantities. In particular, write $ \mathcal H = \mathcal H_k $, $ V = V_k $, $ M = M_k $ and $ \bar M = \bar M_k $. The unindexed $ C $ and $ c $ denote the matrix $ C_k $ and vector $ c_k $, while the integration subscript in $ \int_C $ continues to denote the corridor. Let $ s \in [0,\Delta] $ be elapsed time and $ g \in \mathcal H $ the terminal function. Write $ w (s) = e^{s(\calG+\iu\xi\PC)} g $ and let
\begin{equation}
w_M (s) = \sum_{n=1}^{\bar M} z_n (s) e_n, \qquad z ' = H (\xi) z, \quad w_M (0) = P g.
\end{equation}
The residual outside the trial space is $ r_\xi (s) = (I - P) (\calG + \iu \xi \PC) w_M (s) $. For eigenfunctions alone $ \calG V \subseteq V $, and only the occupation part $ \iu \xi (I - P) \PC w_M $ remains. The edge functions add the diffusion part $ (I - P) \calG w_M $, because $ \calG $ does not preserve $ V $. Duhamel's formula and the full-operator version of \eqref{eq:contract} give
\begin{equation}\label{eq:localerror}
\norm{w(\Delta)-w_M(\Delta)}_{\mathcal H} \le e^{-\mu_1\Delta}  \norm{(I-P)g}_{\mathcal H} + \int_0^\Delta e^{-\mu_1(\Delta-s)} \norm{r_\xi (s)}_{\mathcal H} \dd s.
\end{equation}
This is an a posteriori bound when the finite-dimensional trajectory is available.

For an indicator, the norm of the occupation part is computable from the retained matrix alone:
\begin{equation}\label{eq:residualidentity}
\norm{(I-P)\PC w_M(s)}_{\mathcal H}^2 = z (s)^* (C - C^2) z (s).
\end{equation}
Indeed, $ \PC^2 = \PC $, so $ \norm{\PC w_M}^2 = z^* C z $, while $ \norm{P\PC w_M}^2 = z^* C^2 z $. Their difference proves \eqref{eq:residualidentity}. With exact integrals, $ C - C^2 $ is positive semidefinite. Quadrature error should be monitored if this property is violated numerically.

For the diffusion part, introduce coefficients $ \gamma_n $ and $ \beta_{c,p} $ through the representation $ w_M = \sum_{n \le M} \gamma_n e_n + \sum_{c,p} \beta_{c,p} \chi_{c,p} $, where the coefficients $ \beta_{c,p} $ follow from the edge coefficients of $ z $ through the orthonormalization. Since $ \calG e_n = - \mu_n e_n $ and $ \calG \chi_{c,p} = - \psi_{c,p} $,
\begin{equation}\label{eq:fullresidual}
r_\xi = (I - P) \Big( \iu \xi \ind_C w_M - \sum_{c,p} \beta_{c,p} \psi_{c,p} \Big).
\end{equation}
Its squared norm is the squared norm of the function in parentheses minus the squared norm of its projection, both computed by quadrature from the stored values and the explicit polynomials $ \psi_{c,p} $.

At a transfer, take $ g $ to be the reconstructed function from the next bucket. Its squared projection error is obtained by integrating its squared modulus in the current speed measure and subtracting the squared norm of its projected coefficient vector. Taking the square root gives the projection error in \eqref{eq:localerror}. For the final function $ g = 1 $, the same calculation uses $ \int_D m_k (\dd s) $ and the constant-function projection coefficients.

Let $ d_k (\xi) $ denote the right side of \eqref{eq:localerror} for the approximate terminal function supplied to bucket $ k $, and let $ a_k = e^{-\mu_1^{(k)}\Delta t_k} $. If $ E_k $ is the norm of the total error at the beginning of bucket $ k $, measured in $ \mathcal H_k $, then $E_k \le a_k \gamma_k E_{k+1} + d_k (\xi)$.
At the final bucket $ E_K \le d_K (\xi) $. Hence
\begin{equation}\label{eq:globalerror}
E_1 \le \sum_{k=1}^K \left (\prod_{j=1}^{k-1} a_j \gamma_j \right) d_k (\xi).
\end{equation}
This statement concerns spatial approximation with exact spectral data, integrals and matrix exponentials. Their numerical errors must be added separately. The norms in \eqref{eq:globalerror} are function-space norms. A pointwise transform or price bound requires an additional smoothing estimate. In the experiments, pointwise values are also checked directly under basis refinement.

For the source equation \eqref{eq:source}, replace the occupation part by $ \iu \xi (I - P) \ind_C (1 + w_M) $, while the diffusion part is unchanged. Writing $ x $ for the price argument of $ w_M (s,x) $, the squared norm of the occupation part is
\begin{equation}\label{eq:sourceresidual}
| \xi |^2 \left[ \int_C | 1 + w_M (s, x) |^2 \, m (\dd x) - \norm{Cz(s)+c}_2^2 \right].
\end{equation}
The same Duhamel argument then applies. Thus both payment conventions admit residual diagnostics without constructing a second, larger eigenbasis.

\subsection{Implementation and sensitivities}

For each bucket, spectral data, edge functions, $ C_k $, $ c_k $ and transfer matrices are computed once. Each Fourier frequency then requires backward propagation through the buckets, and the matrices in \eqref{eq:Hmatrix} are dense. We form the bucket exponentials by scaling and squaring, \cite{AlMohyHigham2009}, at cost $ O (\bar M_k^3) $ per bucket and frequency. The spatial interface matrix of the companion paper has dimension $ N - 1 $. It supplies the eigenfunctions but is not the matrix in \eqref{eq:Hmatrix}. This distinction prevents a fixed-layer-count complexity claim from being incorrectly carried over to the accrual transform. Once the transform has been computed, many strikes and caps can be priced by inexpensive integrations against different payoff coefficients.

At a fixed frequency, bucket-parameter sensitivities can be obtained by differentiating the recursion. For one bucket, write $ H = H_k(\xi) $ and $ \Delta = \Delta t_k $. The derivative of its exponential with respect to a parameter $ \theta $ is
\begin{equation}\label{eq:frechet}
\partial_\theta e^{\Delta H} = \int_0^\Delta e^{(\Delta-s)H} (\partial_\theta H) e^{sH} \dd s,
\end{equation}
when $ \Delta $ is fixed. For a general parameter, derivatives of eigenvalues, basis functions, transfer matrices and initial projections must also be included, and a block exponential evaluates \eqref{eq:frechet}, \cite{VanLoan1978}. For a proportional shift of all layer volatilities in bucket $ k $ by a relative amount $ \varepsilon $, $ \varsigma_{i,k} \mapsto (1 + \varepsilon) \varsigma_{i,k} $, these additional terms cancel. The eigenfunctions and edge functions of bucket $ k $ keep their shapes and are multiplied by $ 1 + \varepsilon $ after normalization, $ \Lambda_k $ is multiplied by $ (1 + \varepsilon)^2 $, and the resulting factors in the adjacent transfer matrices, where present, the initial projections and the final evaluation cancel in the price. At $ \varepsilon = 0 $, the bucket vega is then \eqref{eq:frechet} with $ \Delta = \Delta t_k $ and $ \partial_\varepsilon H_k = - 2 \Lambda_k $. Since the Fourier transform is already complex, the usual imaginary-part complex-step formula for a real-valued function cannot be applied to it without modification. Central parameter differences provide an independent numerical check.
\enlargethispage{\baselineskip}
\subsection{Endpoint probability masses}
Survival-contingent payments use the measure
\begin{equation}
\nu_{\mathrm s} (\dd a) = \PP (\alpha_T \in \dd a, \tau > T),
\end{equation}
whose total mass is the survival probability, while retained accrual uses the probability law $ \nu_{\mathrm r} $ of $ \alpha_T $. Denoting either measure by $ \nu $, its endpoint masses are $ p_0 = \nu(\{0\}) $ and $ p_1 = \nu(\{1\}) $. With $ \delta_b $ the unit point mass at $ b \in \{0,1\} $ and $ q $ the density of the restriction of $ \nu $ to $ (0,1) $, when it exists, the decomposition is
\begin{equation}\label{eq:measure}
\nu (\dd a) = p_0 \delta_0 (\dd a) + p_1 \delta_1 (\dd a) + q (a) \dd a,
\end{equation}

For the survival measure, $ p_1 $ is the probability of remaining in the corridor for the whole interval, provided $ S_* \in C $. It is obtained by composing the ordinary killed bucket operators on $ C $. If the initial point is outside the closed corridor, $ p_0 $ is the probability of surviving until $ T $ within the connected component of $ D \setminus \overline C $ containing that point. The same bucket machinery computes it. The other endpoint mass is then zero. Both endpoint masses vanish at a corridor edge for the nondegenerate diffusion considered here.

For retained accrual, $ p_1 $ has the same interpretation. The mass $ p_0 $ also includes paths that exit through a contractual barrier before entering the corridor. In the relevant exterior component, compute the probability of avoiding corridor entry until $ T $ or contractual exit. Its backward problem has value zero on the corridor boundary, value one on a contractual exit boundary, and terminal value one. This is distinct from survival in that component until $ T $.

Treating the endpoint masses separately prevents their nondecaying Fourier components from being mistaken for slow convergence of the continuous density. It also preserves their exact contribution to a digital payoff whose threshold coincides with an endpoint.

\subsection{A cosine representation on the exact support}

Let $ \Phi $ denote $ \Xi $ or $ \chi $, according to the payment convention. For integers $ n \ge 0 $, define $\eta_n = \Rea \Phi (n \pi / T) - p_0 - (- 1)^n p_1$. These are the cosine moments of the continuous part of the accrued-fraction distribution. Formally, $q (a) = \eta_0 + 2 \sum_{n=1}^{\infty} \eta_n \cos (n \pi a)$. The interval $ [0, 1] $ is the exact support, so there is no separate truncation of the accrual domain. Fourier-cosine pricing uses the relationship between characteristic functions and cosine coefficients, \cite{FangOosterlee2008}.

For a payoff $ h $, define
\begin{equation}
H_n [h] = \int_0^1 h (a) \cos (n \pi a) \dd a.
\end{equation}
For an integer Fourier cutoff $ F \ge 1 $, a truncated price is
{\abovedisplayskip=\abovedisplayshortskip
\abovedisplayshortskip=\abovedisplayshortskip
\begin{equation}\label{eq:cosprice}
V_F [h] = e^{-rT} \left[ p_0h(0)+p_1h(1)+\eta_0H_0[h] + 2 \sum_{n=1}^F\eta_nH_n[h] \right].
\end{equation}
}
For the accrual Call and $0 < K_A < 1$,
\begin{equation}
H_n[h_{\mathrm{call}}] =
\begin{cases}
\tfrac{1}{2}(1 - K_A)^2, & n = 0, \\[4pt]
[(-1)^n - \cos(n\pi K_A)]/(n\pi)^2, & n \ge 1.
\end{cases}
\end{equation}

For the digital,
\begin{equation}
H_n[h_{\mathrm{dig}}] =
\begin{cases}
1 - K_A, & n = 0, \\[4pt]
-\sin(n\pi K_A)/(n\pi), & n \ge 1.
\end{cases}
\end{equation}
The identity $ \min (a, c) = a - (a - c)^+ $ gives the capped-coupon coefficients directly.

The cumulative distribution function (CDF), or cumulative mass for the survival measure, is approximated for $ 0 < a < 1 $ by
\vspace{-1em}
\begin{equation}\label{eq:cdf}
F_F (a) = p_0 + \eta_0 a + 2 \sum_{n=1}^F \eta_n \frac{\sin(n\pi a)} {n\pi}.
\end{equation}
Its total mass is $ \Xi (0) $ for the survival measure and one for retained accrual. Conditional CDFs require division by $ \Xi (0) $ in the first case. Density or CDF values from a finite expansion can violate positivity or monotonicity. We monitor these violations in the numerical evaluation.

Endpoint masses and endpoint density singularities are different objects. Even when the masses vanish, the continuous density may be singular near zero or one. If endpoint asymptotics are available, their transform contribution can be removed before the cosine expansion and their payoff integral restored analytically or by quadrature. The single-bucket coefficients must not be transferred unchanged to a multi-bucket calculation. We therefore fit the two leading terms at each end to the computed transform at the frequencies $ n \pi / T $ with $ F / 2 \le n \le F $, with the endpoint masses fixed at their computed values, as in \cite{ItkinMuravey2026}. The numerical comparisons include both this subtraction and the plain expansion.

\section{Numerical experiments}\label{sec:numerics}

All experiments use $ T = 1 $ and $ r = 0 $, so the values are undiscounted. Each bucket retains $ M_k = M $ eigenfunctions and the six edge functions, and the cosine expansions use the computed endpoint masses and two fitted endpoint terms at each end.

\subsection{Two-bucket experiment: the order of volatility}

The first experiment isolates volatility timing for unit-notional claims with $ S_* = 100 $, $ D = (60, 140) $, $ C = (95, 105) $ and $ \varsigma_0 = 20 $ in price units per square root of a year. The volatility is $ \varsigma(t,s) = a(t)\varsigma_0 $, where the positive multiplier $ a(t) $ takes constant values on two equal buckets. The high-then-low (HL) and low-then-high (LH) schedules are
\begin{equation}
a_{\mathrm{HL}}^2 (t) =
\begin{cases}
1.6, & 0 < t \le 1 / 2, \\
0.4, & 1 / 2 < t \le 1,
\end{cases}
\qquad
a_{\mathrm{LH}}^2 (t) =
\begin{cases}
0.4, & 0 < t \le 1 / 2, \\
1.6, & 1 / 2 < t \le 1.
\end{cases}
\end{equation}
The integrated variance clock is $ \Theta(t) = \int_0^t a^2(u) \dd u $. Both schedules and the homogeneous comparator $ a(t) = 1 $ satisfy $ \Theta(T) = 1 $.

Let $ \calG_0 = \tfrac12 \varsigma_0^2 \partial_{ss} $ be the homogeneous generator with the same absorbing barriers. Without occupation weighting, the bucket generators are scalar multiples of $ \calG_0 $. Hence both ordered products equal $ e^{\Theta(T)\calG_0} $. Every terminal-price claim with the same fixed knock-out barriers therefore has the same value at this final maturity. This equality does not assert a match at intermediate maturities.

Calendar-time occupation does depend on the intermediate clock. For example, if $ \mathcal P_s = e^{s\calG_0} $ is the killed homogeneous semigroup, then
\vspace{-1em}
\begin{equation}\label{eq:orderingmean}
\EE[A_T \ind_{\{\tau>T\}}] = \int_0^T \left[\mathcal P_{\Theta(t)} \left\{\ind_C\,
\mathcal P_{\Theta(T)-\Theta(t)}1\right\} \right] (S_*) \dd t.
\end{equation}
The right side depends on $ \Theta (t) $ throughout the interval. It is not determined by $ \Theta (T) $. The occupation-weighted operators need not commute because multiplication by $ \ind_C $ does not commute with the diffusion semigroup.

\begin{table}[!htb]
\centering
\small
\caption{Two-bucket experiment: survival-contingent values for the high-then-low, low-then-high and constant schedules, with $ M = 96 $ and $ F = 512 $.}
\label{tab:ordering}
\begin{tabular}{lccc}
\toprule
Quantity & High then low & Low then high & Constant \\
\midrule
Survival probability & 0.908999 & 0.908999 & 0.908999 \\
Expected accrued fraction & 0.282723 & 0.421171 & 0.327508 \\
Accrual Call, $ K_A = 0.5 $ & 0.029170 & 0.056898 & 0.030407 \\
Digital accrual, $ K_A = 0.5 $ & 0.194414 & 0.409318 & 0.234956 \\
Capped coupon, $ c = 0.5 $ & 0.253553 & 0.364273 & 0.297101 \\
\bottomrule
\end{tabular}
\end{table}

\Cref{tab:ordering} reports the results. The survival probability is the same for the three schedules, as the equality of the ordered products requires, and agrees with its exact series to $ 10^{-13} $. The expected accrued fraction rises from 0.283 for HL to 0.421 for LH, because LH keeps the price near the corridor while the volatility is low. The Galerkin moment equations reproduce \eqref{eq:orderingmean} to $ 10^{-9} $. The accrual Call and the digital nearly double from HL to LH, although every terminal claim has the same value.

\subsection{Changing level and skew}

The second test uses the twelve-bucket surface of the companion paper on the breakpoints 80, 85, 89.5, 93.5, 97, 100, 103, 106.5, 110.5, 115 and 120. Let the base layer volatilities $ \bar \varsigma_i $, $ i = 1,\ldots,10 $, be 18, 15, 12.5, 11, 10, 9.5, 10, 11, 12.5 and 14, respectively. For $ k = 1,\ldots,12 $, define $ \theta_k = (k - 1/2)/12 $ and set
\begin{equation}\label{eq:testsuf}
\varsigma_{i,k} = \bar \varsigma_i (1.2 - 0.4 \theta_k) + 2 \left( \theta_k - \tfrac12 \right) \frac{i - 5.5}{4.5}.
\end{equation}
The corridor is $ C = (93.5, 106.5) $. We start from its centre $ S_* = 100 $, from both edges, from the exterior point 90 and from 81, near the lower barrier.

\begin{table}[!htb]
\centering
\small
\caption{Twelve-bucket surface: endpoint masses and prices of the accrual Call and digital with $ K_A = 0.5 $ and the capped coupon with $ c = 0.5 $, $ M = 96 $, $ F = 256 $.}
\label{tab:surface}
\resizebox{\linewidth}{!}{%
\begin{tabular}{l c c c c c c c c c c}
\toprule
& & & \multicolumn{4}{c}{Forfeited at the barrier} & \multicolumn{4}{c}{Retained at the barrier} \\
\cmidrule(lr){4-7} \cmidrule(lr){8-11}
$ S_* $ & $ \PP (\tau > T) $ & $ p_1 $ & $ p_0 $ & Call & Digital & Cap & $ p_0 $ & Call & Digital & Cap \\
\midrule
100 & 0.830168 & 0.069887 & 0 & 0.234546 & 0.697826 & 0.395684 & 0 & 0.236309 & 0.716869 & 0.442311 \\
93.5 & 0.685647 & 0 & 0 & 0.149292 & 0.514847 & 0.311245 & 0 & 0.150119 & 0.524529 & 0.348189 \\
106.5 & 0.736567 & 0 & 0 & 0.141255 & 0.497062 & 0.315022 & 0 & 0.142005 & 0.505798 & 0.346570 \\
90 & 0.537576 & 0 & 0.002014 & 0.086230 & 0.353072 & 0.230134 & 0.260398 & 0.086525 & 0.357000 & 0.251212 \\
81 & 0.056520 & 0 & 0.000511 & 0.006478 & 0.031996 & 0.022710 & 0.926215 & 0.006490 & 0.032181 & 0.024309 \\
\bottomrule
\end{tabular}}
\end{table}

\Cref{tab:surface} shows the results. From the corridor centre the price stays in the corridor for the whole year with probability 0.070, which is the mass $ p_1 $. From an edge both masses vanish, and the density has inverse square-root singularities at both ends. The fitted endpoint terms then matter: without them the prices differ from the refined values by up to $ 1.6 \times 10^{-5} $, with them by at most $ 5 \times 10^{-7} $. From 81 the two conventions differ most. A forfeited accrual survives with probability 0.057, while a retained accrual is worthless only if the corridor is never reached, which has probability 0.926. The first moments of the inverted laws agree with the Galerkin moment equations to $ 3 \times 10^{-7} $, and the retained first moment from these equations agrees with the running-reward recursion of the companion paper to $ 3 \times 10^{-15} $. In four stress tests, doubling $ M $ from 48 changes the prices by less than $ 10^{-7} $.

\subsection{Independent solvers and matched accuracy}

The comparison uses the survival-contingent accrual Call with $ K_A = 0.5 $ and the CDF at $ a \in \{ 0.2, 0.4, 0.6, 0.8 \} $, from $ S_* = 100 $ on the surface \eqref{eq:testsuf}. The reference is the spectral solution with $ M = 144 $ and $ F = 512 $. Its Call price changes by $ 3 \times 10^{-10} $ when $ M $ is raised from 96. With $ M = 96 $, raising $ F $ from 512 to 1024 changes the Call by $ 3.5 \times 10^{-8} $ and the CDF values by at most $ 1.2 \times 10^{-7} $, which provides an estimate of the remaining Fourier truncation error. The transformed FD comparator uses Crank--Nicolson, and the augmented-state comparator uses implicit Euler with an additional grid in accrued time. Their spatial and temporal resolution parameters are $ n $ and $ n_t $, respectively, with target spacings $ (B_+ - B_-)/n $ and $ T/n_t $.

\begin{table}[!htb]
\centering
\small
\caption{Matched-accuracy comparison: Call and largest CDF errors, total time, and time for twenty further payoffs, in seconds on one 2.1 GHz core. }
\label{tab:cost}
\resizebox{\linewidth}{!}{%
\begin{tabular}{llcccc}
\toprule
Method & Resolution & Call error & CDF error & Time (s) & 20 payoffs (s) \\
\midrule
Spectral & $ M = 24 $, $ F = 64 $ & $ 3.1 \times 10^{-6} $ & $ 1.2 \times 10^{-5} $ & 0.43 & 0.002 \\
Spectral & $ M = 48 $, $ F = 128 $ & $ 7.4 \times 10^{-7} $ & $ 1.8 \times 10^{-6} $ & 1.3 & 0.002 \\
Spectral & $ M = 96 $, $ F = 256 $ & $ 1.5 \times 10^{-7} $ & $ 4.9 \times 10^{-7} $ & 12 & 0.002 \\
Transformed FD & $ n = 400 $, $ n_t = 1600 $, $ F = 128 $ & $ 1.1 \times 10^{-4} $ & $ 6.0 \times 10^{-4} $ & 3.3 & 0.002 \\
Transformed FD & $ n = 400 $, $ n_t = 6400 $, $ F = 128 $ & $ 4.8 \times 10^{-6} $ & $ 1.7 \times 10^{-5} $ & 13 & 0.002 \\
Transformed FD & $ n = 800 $, $ n_t = 6400 $, $ F = 128 $ & $ 2.4 \times 10^{-6} $ & $ 1.8 \times 10^{-5} $ & 28 & 0.002 \\
Augmented FD & $ n = 400 $, $ n_t = 480 $ & $ 5.7 \times 10^{-4} $ & $ 1.1 \times 10^{-3} $ & 9.2 & rerun \\
Augmented FD & $ n = 400 $, $ n_t = 960 $ & $ 2.8 \times 10^{-4} $ & $ 5.6 \times 10^{-4} $ & 55 & rerun \\
Augmented FD & extrapolated & $ 3.1 \times 10^{-6} $ & $ 7.3 \times 10^{-6} $ & 64 & rerun \\
\bottomrule
\end{tabular}}
\end{table}

The spectral method with dense exponentials reaches a Call error of $ 7.4 \times 10^{-7} $ in 1.3 seconds. The transformed FD solver needs 6400 time steps to reach $ 5 \times 10^{-6} $, because the Crank--Nicolson time step of our implementation must resolve the rotation $ e^{\iu \xi t} $ at the highest frequency, and refining its grid alone does not reduce the CDF error. The augmented-state solver is first order in time, and extrapolation from 480 and 960 steps gives $ 3 \times 10^{-6} $ after 64 seconds. Once a transform is stored, twenty further payoffs cost 2 milliseconds, while the augmented solver must carry every payoff from the start. Krylov exponential actions agreed with dense exponentials to $ 2 \times 10^{-12} $ at tolerance $ 10^{-12} $, but were slower in every test, coming within 16 percent of their cost only for weekly buckets.

\subsection{Convergence, identities and sensitivities}

\begin{figure}[!htb]
\centering
\includegraphics[width=\textwidth]{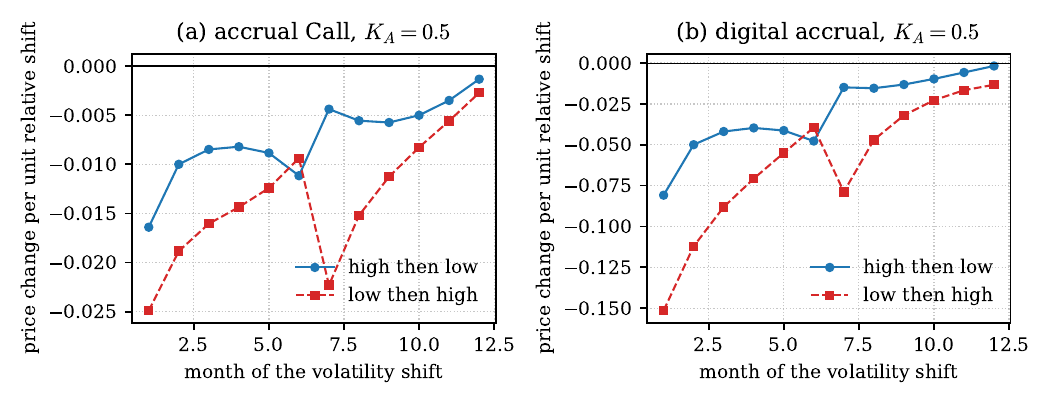}
\caption{Bucket vegas of the survival-contingent accrual Call (a) and digital (b) with $ K_A = 0.5 $ for the schedules HL and LH on twelve monthly buckets: price change per unit relative shift of all layer volatilities in the given month.}
\label{fig:vega}
\end{figure}

On the surface the edge functions reduce the transform error at a given basis size by two to four orders. At $ F = 512 $ the Call price changes by $ 1.2 \times 10^{-6} $, $ 7 \times 10^{-8} $ and $ 3 \times 10^{-10} $ between $ M = 24, 48, 96 $ and $ M = 144 $. The Fourier cut-off then dominates. With $ M = 144 $, the cut-offs $ F = 128 $ and $ 256 $ give Call errors of $ 7.3 \times 10^{-7} $ and $ 1.5 \times 10^{-7} $ with the fitted endpoint terms, and $ 1.9 \times 10^{-5} $ and $ 6.6 \times 10^{-6} $ without them. With its diffusion part included, the residual bound of \cref{sec:spectral} for $ M = 48 $ exceeds the $ \mathcal H_1 $-norm error of the transformed solution by five to seven orders. Both of its terms, the projection error of the terminal function, damped only at the smallest diffusion eigenvalue in each bucket, and the integrated residual, are of order $ 10^{-2} $.

\Cref{fig:vega} shows bucket vegas of the accrual Call and the digital for the schedules HL and LH, split into twelve monthly buckets. They follow from \eqref{eq:frechet} with $ \partial_\varepsilon H_k = - 2 \Lambda_k $ and agree with central differences of the whole pricing chain, including the rebuilt basis, to $ 1.5 \times 10^{-8} $. All bucket vegas are negative, so more volatility in any month lowers both claims. The largest sensitivity is to the first month. Both schedules show a second peak in the high-volatility month next to the change of regime, month six for HL and month seven for LH. In the first months the digital vegas of LH are about twice those of HL. For a terminal claim with the same barriers, the value depends on the schedule only through $ \Theta (T) $. Its bucket vega is therefore proportional to the variance contributed by the month and is constant within each half. The variation of the accrual vegas within each half is an effect of path dependence.

\section{Conclusion}\label{sec:conclusion}

Nonlinear range accruals under tiled local volatility (piecewise-constant in time and price) can be priced without a state variable for the accrued time. The Fourier occupation transform is propagated bucket by bucket in a fixed real basis, in which the corridor indicator is a real symmetric matrix. Edge functions restore the derivative jumps imposed by the corridor indicator and reduce the transform error by two to four orders. Each bucket step is a matrix exponential, so the time integration within a bucket has no discretization error beyond the tolerance of the exponential.

In the tests the prices converged to about $ 10^{-7} $, and at matched accuracy the spectral method was faster than both finite-difference comparators, mainly because it needs no time stepping within a bucket. With the terminal law fixed, reversing the order of high and low volatility nearly doubled the accrual Call and the digital, an effect that calibration to the terminal law at a single maturity cannot identify. Krylov exponential actions were slower than dense exponentials at the basis sizes used here and approached them only for weekly buckets.

\section*{Acknowledgments}

\noindent During the preparation of this work, the author used GPT-6 Astra and Claude Opus 5.5 for the purpose of validating mathematical proofs, reviewing Python source code, and refining the English language and phrasing of the manuscript. Following the use of these tools, the author thoroughly reviewed, verified, and edited the output. The author assume full responsibility for the mathematical accuracy, logical integrity of the proofs, and final content of this manuscript.

\printbibliography[title={References}]

\subsection*{Disclosure statement}

No potential conflict of interest was reported by the authors.

\subsection*{Funding}

No funding was received.

\subsection*{Disclaimer}

Opinions expressed here are author's own, and do not represent views of their employers. A standard disclaimer applies.

\appendix

\appendixpage
\numberwithin{equation}{section}
\setcounter{equation}{0}

\section{Edge functions} \label{app:edge}

\paragraph{Jump conditions.} Let $ \mathcal A = \calG_k + \iu \xi \PC $ on the domain of $ \calG_k $, which consists of functions vanishing at $ B_\pm $ whose values and first derivatives are continuous and whose second derivatives are square integrable. The multiplication operator $ \iu \xi \PC $ is bounded, so $ \mathcal A $ generates an analytic semigroup and $ w (s) = e^{s \mathcal A} g $ lies in the domain of $ \mathcal A^2 $ for $ s > 0 $. Hence $ \mathcal A w = \tfrac12 \varsigma_k^2 w'' + \iu \xi \ind_C w $ is continuous with a continuous first derivative. At a corridor edge $ y_c $ the indicator jumps by $ [ \ind_C ] = \pm 1 $, while $ w $ and $ w' $ are continuous. Continuity of $ \mathcal A w $ gives the first identity in \eqref{eq:jumps}. Continuity of $ (\mathcal A w)' $, which equals $ (\tfrac12 \varsigma_k^2 w'')' + \iu \xi \ind_C w' $ on each side, gives the second. Repeating the argument with $ \mathcal A^2 w $ produces jumps of higher derivatives that involve $ w'' $ and $ \xi^2 $. The edge function with $ p = 2 $ addresses the first of these.

\paragraph{Construction.} Fix the bucket $ k $, edge index $ c $ and degree $ p $, and abbreviate $ \chi_{c,p}^{(k)} $ as $ \chi $ in this construction and its orthogonalization. On layer $ i $, use the local price coordinate $ t = s - Y_{i-1} $. Define the coefficients $ \psi_{i,q} $ by the expansion $ \psi_{c,p} (s) = \sum_{q = 0}^{p} \psi_{i,q} t^q $, with all coefficients zero on layers below $ y_c $. Let $ \chi_{i-1} $ and $ \chi_{i-1}' $ denote the value and slope at $ Y_{i-1} $. The equation $ - \tfrac12 \varsigma_{i,k}^2 \chi'' = \psi_{c,p} $ gives
\vspace{-\baselineskip}
\[
\chi (s) = \chi_{i-1} + \chi_{i-1}' \, t - \frac{2}{\varsigma_{i,k}^2} \sum_{q = 0}^{p} \frac{\psi_{i,q} \, t^{q+2}}{(q+1)(q+2)},
\]
Starting from $ \chi (B_-) = 0 $ with zero slope and propagating values and slopes across the layers gives a particular solution that is continuous with a continuous derivative. Adding the multiple of $ s - B_- $ that makes $ \chi (B_+) = 0 $ gives $ \chi_{c,p}^{(k)} $. Values and derivatives are exact at every point.
\enlargethispage{1\baselineskip}

\paragraph{Orthogonalization.} Let $ \pi_n = \langle \chi, e_n^{(k)} \rangle_{\mathcal H_k} $ for $ 1 \le n \le M_k $, so that $ \pi_n = \langle \psi_{c,p}, e_n^{(k)} \rangle_{\mathcal H_k} / \mu_n^{(k)} $. Integration by parts shows two contributions to $ \langle \psi_{c,p}, e_n^{(k)} \rangle_{\mathcal H_k} $. The jump of the $ p $th derivative of $ \psi_{c,p} $ at $ y_c $ gives a term of order $ n^{-p-1} $, and the nonzero value $ \psi_{c,p} (B_+) $ gives a term of order $ n^{-1} $ from the upper barrier. Hence $ \pi_n = O (n^{-3}) $ for every $ p $, and the orthogonal part $ \chi - \sum_{n \le M_k} \pi_n e_n^{(k)} $ has a norm of order $ M_k^{-5/2} $ relative to $ \chi $. Computing it by subtraction at a point therefore loses about $ \tfrac52 \log_{10} M_k $ digits. The barrier term is common to the three edge functions of an edge, up to the factor $ \psi_{c,p} (B_+) $, so their orthogonal parts are nearly linearly dependent, and normalization amplifies the rounding error further. A source multiplied by a power of $ B_+ - s $ would remove the barrier term, but we have not used this modification. If the orthogonal part were recomputed from $ \chi $ at every use, this error would couple the edge functions to the slowly decaying eigenfunctions. In our tests it changed the survival probability by $ 2 \times 10^{-7} $.

We avoid this in three steps. First, the orthogonal part is evaluated at the quadrature nodes, its remaining projections on the eigenfunctions are computed by quadrature, and they are subtracted from the stored node values. Second, the six stored functions are orthonormalized by a Cholesky factorization of their Gram matrix. Third, the energy block between eigenfunctions and edge functions is set to its exact value zero, and the edge block is computed from the stored derivatives. All matrices of \cref{sec:galerkin} are assembled from the stored node values, and point values at the spot are computed from the polynomial representation. The eigenfunctions remain orthonormal to rounding. In the single-bucket test the largest deviation of the quadrature Gram matrix from the identity, which occurs in the edge block, is $ 4 \times 10^{-8} $ for $ M_k = 48 $ and $ 6 \times 10^{-6} $ for $ M_k = 144 $. On the twelve-bucket surface with $ M_k = 96 $ it is $ 2 \times 10^{-7} $. Using the measured Gram matrices as mass matrices changes the tested transforms by about $ 10^{-14} $, indicating negligible sensitivity to this defect in these calculations.

\begin{table}[!htb]
\centering
\small
\caption{Single bucket with the base layer volatilities $ \bar \varsigma_i $ held fixed, $ S_* = 101 $, $ C = (97, 103) $ and $ T = 1 $: absolute error of $ \Xi (\xi) $ against the exact transform of the companion paper.}
\label{tab:single}
\sisetup{
  detect-all,
  table-number-alignment = center,
  exponent-product       = \times,
}
\newcommand{\numcol}[1]{#1}
\begin{tabular}{
  l
  r
  S[table-format=1.1e-2, table-align-exponent=true]
  S[table-format=1.1e-2, table-align-exponent=true]
  S[table-format=1.1e-2, table-align-exponent=true]
  S[table-format=1.1e-2, table-align-exponent=true]
}
\toprule
Basis & {$M$} & {$\xi = \pi$} & {$\xi = 16\pi$} & {$\xi = 64\pi$} & {$\xi = 128\pi$} \\
\midrule
\multirow{4}{*}{Eigenfunctions}
 & 24  & 4.4e-4  & 2.4e-4  & 4.2e-4  & 5.8e-4  \\
 & 48  & 2.9e-5  & 3.1e-5  & 4.3e-5  & 6.0e-5  \\
 & 96  & 9.2e-6  & 4.3e-6  & 9.4e-6  & 1.3e-5  \\
 & 144 & 6.7e-7  & 6.0e-7  & 5.1e-7  & 6.1e-7  \\
\addlinespace
\multirow{4}{*}{Enriched}
 & 24  & 2.6e-7  & 3.3e-6  & 3.3e-5  & 9.4e-5  \\
 & 48  & 8.1e-9  & 2.8e-7  & 2.3e-6  & 6.7e-6  \\
 & 96  & 1.2e-9  & 9.4e-9  & 7.0e-8  & 2.0e-7  \\
 & 144 & 5.5e-11 & 6.8e-10 & 4.2e-9  & 1.1e-8  \\
\bottomrule
\end{tabular}
\end{table}

\begin{table}[!htb]
\centering
\small
\caption{Twelve-bucket surface, $ S_* = 100 $: absolute error of $ \Xi (\xi) $ against the enriched solution with $ M = 192 $. The last row uses Richardson-extrapolated transformed FD values on 800 and 1600 intervals with 25600 time steps.}
\label{tab:multi}
\begin{tabular}{
  l
  r
  S[table-format=1.1e-2, table-align-exponent=true]
  S[table-format=1.1e-2, table-align-exponent=true]
  S[table-format=1.1e-2, table-align-exponent=true]
  S[table-format=1.1e-2, table-align-exponent=true]
  S[table-format=1.1e-2, table-align-exponent=true]
}
\toprule
Basis & {$M$} & {$\xi = \pi$} & {$\xi = 4\pi$} & {$\xi = 16\pi$} & {$\xi = 64\pi$} & {$\xi = 128\pi$} \\
\midrule
\multirow{2}{*}{Eigenfunctions}
 & 48 & 8.7e-6 & 3.4e-5 & 1.1e-4 & 3.9e-4 & 7.6e-4 \\
 & 96 & 2.3e-6 & 5.2e-6 & 1.5e-5 & 5.0e-5 & 9.4e-5 \\
\addlinespace
\multirow{3}{*}{Enriched}
 & 24 & 1.5e-7 & 4.5e-7 & 1.5e-6 & 5.1e-5 & 2.8e-4 \\
 & 48 & 7.7e-9 & 2.7e-8 & 1.3e-7 & 7.5e-7 & 6.0e-6 \\
 & 96 & 3.4e-10 & 1.2e-9 & 6.2e-9 & 4.2e-8 & 1.4e-7 \\
\addlinespace
Transformed FD & & 2.9e-9 & 5.2e-8 & 2.2e-6 & & \\
\bottomrule
\end{tabular}

\end{table}

\paragraph{Accuracy.} \Cref{tab:single} compares the plain and the enriched bases with the exact single-bucket transform, and \cref{tab:multi} gives the corresponding errors on the twelve-bucket surface. On a single bucket with $ M_k = 144 $, where the exact transform is available, the edge functions reduce the transform error from about $ 6 \times 10^{-7} $ to between $ 5 \times 10^{-11} $ and $ 1.1 \times 10^{-8} $ for $ \xi \le 128 \pi $.

\section{Krylov approximation of the bucket exponentials}\label{app:krylov}
The alternative implementation computes exponential actions by the Krylov approximation of \cite{ItkinDF2026}. Dissipativity of $ H_k (\xi) $ allows an integral error bound based on the Arnoldi residual, \cite{SaadKrylov1992,HochbruckLubich1997}, which we evaluate by quadrature as an error estimate.

\paragraph{Error bound.} For a matrix $ H $ and a nonzero vector $ v $, set $ \beta = \norm{v}_2 $. Let $ m $ be the Krylov dimension and $ u_j $, $ j = 1,\ldots,m $, the coordinate unit vectors of $ \mathbb C^m $. The Arnoldi process builds an orthonormal basis $ W_m $ of the span of $ v, H v, \ldots, H^{m-1} v $, an upper Hessenberg matrix $ \widetilde H_m $, a unit vector $ w_{m+1} $ orthogonal to the columns of $ W_m $, and a nonnegative residual coefficient $ \tilde h_{m+1,m} $ satisfying $ H W_m = W_m \widetilde H_m + \tilde h_{m+1,m} w_{m+1} u_m^\top $. The Krylov approximation of $ e^{t H} v $ is $ y_m (t) = \beta W_m e^{t \widetilde H_m} u_1 $. If $ \norm{e^{t H}}_2 \le 1 $ for $ t \ge 0 $, as for $ H_k (\xi) $ by \cref{prop:stable}, then for any propagation time $ \Delta > 0 $,
\begin{equation}\label{eq:krylovbound}
\norm{e^{\Delta H} v - y_m (\Delta)}_2 \le \beta \, \tilde h_{m+1,m} \int_0^{\Delta} \left| u_m^\top e^{s \widetilde H_m} u_1 \right| \dd s.
\end{equation}
Indeed, $ y_m (0) = v $ and $ y_m' = H y_m - \beta \tilde h_{m+1,m} \left( u_m^\top e^{t \widetilde H_m} u_1 \right) w_{m+1} $. The error $ \epsilon (t) = e^{t H} v - y_m (t) $ therefore solves $ \epsilon' = H \epsilon + \beta \tilde h_{m+1,m} \left( u_m^\top e^{t \widetilde H_m} u_1 \right) w_{m+1} $ with $ \epsilon (0) = 0 $, and Duhamel's formula with the bound on $ e^{t H} $ gives \eqref{eq:krylovbound}. For the retained transform, set $ \kappa = | \xi | \Delta t_k \norm{c_k}_2 $. We apply the method to the augmented matrix of \eqref{eq:augexp}, whose exponential has norm at most $ (2 + \kappa^2)^{1/2} $, and multiply the bound by this factor.

\paragraph{Implementation.} The integral in \eqref{eq:krylovbound} is evaluated by the trapezoidal rule with $ n_s $ subintervals, using powers of $ e^{\Delta t_k \widetilde H_m / n_s} $. Let $ \lambda $ range over the eigenvalues of $ \widetilde H_m $. To resolve the oscillation of the integrand, choose $ n_s $ as the larger of 16 and $ \lceil 2 \Delta t_k \max_{\lambda} | \operatorname{Im} \lambda | \rceil $. Quadrature can still underestimate the integral, so the result is an error estimate, not a guaranteed bound. A fixed rule with 16 subintervals can miss an oscillating integrand. A guaranteed evaluation through the Cauchy--Schwarz inequality and a Lyapunov equation for the Gramian of the integrand is limited by rounding to about the square root of the machine precision, and in our tests it forced the full Krylov dimension. All frequencies of a chunk are processed together, each with its own Arnoldi recursion, so that the products with $ C_k $ and $ \Lambda_k $ are matrix products. Orthogonalization uses classical Gram--Schmidt with one reorthogonalization. The error estimate is first checked at the dimension used for the same frequency in the previous bucket and then every four steps. Let $ \lambda_{\max} $ be the largest eigenvalue of $ \Lambda_k $. In the first bucket the starting dimension is chosen using the diffusion-based heuristic $ 0.75 (\lambda_{\max} \Delta t_k \log 10^{12})^{1/2} $. This heuristic is based on the Chebyshev estimate for the exponential on $ [ - \lambda_{\max} \Delta t_k, 0 ] $. For $ 7 \times 7 $ Hermitian test matrices $ C $ satisfying $ 0 < C < I $, we ran 900 tests with the dissipative matrices $ - I + \iu \xi C $ and $ \xi \le 3000 $. In these tests, the estimate never fell below the true error, and on the twelve-bucket surface the Krylov and dense transforms agree to $ 2 \times 10^{-12} $. If a prescribed maximal dimension is reached before the tolerance, the code flags the frequency as not converged.

\begin{table}[!htb]
\centering
\small
\caption{Surface \eqref{eq:testsuf} on $ K $ equal buckets, $ S_* = 100 $, $ M = 48 $ with six edge functions and $ F = 128 $: mean Krylov dimension at tolerance $ 10^{-12} $, transform times in seconds and survival-contingent prices with $ K_A = 0.5 $. Krylov and dense prices agree to $ 10^{-12} $.}
\label{tab:krylov}
\begin{tabular}{rccccc}
\toprule
$ K $ & Mean $ m $ & Krylov (s) & Dense (s) & Call & Digital \\
\midrule
1 & 54.0 & 0.64 & 0.11 & 0.249113 & 0.731795 \\
4 & 54.0 & 1.66 & 0.44 & 0.235449 & 0.699178 \\
12 & 51.3 & 4.12 & 1.11 & 0.234547 & 0.697827 \\
52 & 29.9 & 5.45 & 4.72 & 0.234446 & 0.697659 \\
\bottomrule
\end{tabular}
\end{table}

\paragraph{Cost against the bucket length.} \Cref{tab:krylov} samples the surface \eqref{eq:testsuf} at the midpoints of $ K $ equal buckets. The Krylov dimension equals the full dimension 54 for one and four buckets and falls to 30 for weekly buckets. Dense exponentials were faster for every $ K $ in our implementation, and the Krylov actions came within 16 percent of them for weekly buckets. The prices change with $ K $ because the model changes, not because of the numerics.

\section{Finite-difference benchmarks}\label{app:fd}
\paragraph{Transformed equation.} The grid has a node on every breakpoint and on the spot, with spacing close to $ (B_+ - B_-) / n $ in between. The generator at a node is the speed-measure finite volume of the companion paper. The corridor indicator at a node is the fraction of its control volume inside the corridor, measured in the speed measure. Each bucket is advanced by Crank--Nicolson steps that end on the bucket edges, with four implicit Euler half steps at the start of the survival transform. All frequencies are advanced together, since their tridiagonal systems form one block system that is factored once per bucket and step length.

The phase factor $ e^{\iu \xi t} $ must be resolved in time. For a step of length $ \delta $, the Crank--Nicolson amplification factor on the corridor, $ (1 + \iu \xi \delta / 2) / (1 - \iu \xi \delta / 2) $, has modulus one and phase error $ (\xi \delta)^3 / 12 $. Over a unit interval this accumulates to $ \xi^3 \delta^2 / 12 $, which is about $ 0.26 $ radians for $ \xi = 64 \pi $ and 1600 steps. With this Crank--Nicolson implementation, accurate high frequencies therefore require many more time steps than space intervals. The cost belongs to the time stepping, not to the spatial finite differences, and a time integrator that resolves the phase would reduce it. The spectral recursion has no time discretization within a bucket.

\paragraph{Augmented state.} The second reference solution extends the scheme of \cite{ItkinMuravey2026} to several buckets. It marches backward with implicit Euler on the same grid and carries the accrued time on a grid whose spacing equals the time step. The transport in accrued time is then a shift by one cell at nodes inside the corridor, and at corridor-edge nodes the shifted and unshifted values are weighted by the corridor fraction of the control volume. Let $ a $ denote the accrued time at the barrier. The boundary value is zero for forfeited claims and $ h (a / T) $ for retained claims. The scheme is first order in time and in accrued time. Its cost grows like the number of space intervals times the square of the number of time steps.

\paragraph{Endpoint masses.} In the FD rows of the cost comparison the endpoint masses are computed by the fitted Crank--Nicolson scheme on the corresponding sub-strips, so that the FD route uses no spectral input.

\section{Additional results}\label{app:results}

\paragraph{Separating numerical errors.}

There are three main numerical errors: spatial projection, matrix-exponential evaluation, and Fourier truncation. Eigenvalue and overlap-integral errors enter the first two stages. Refining $ M_k $ at fixed $ F $, and then $ F $ at fixed sufficiently large $ M_k $, distinguishes spatial errors from inversion errors. High frequencies require particular attention because the residual in \eqref{eq:fullresidual} depends on $ \xi $.

If the continuous cosine moments have errors $ \delta \eta_n $, their contribution to the undiscounted price error in \eqref{eq:cosprice} is bounded by
$| \delta \eta_0 | \, | H_0 [h] | + 2 \sum_{n=1}^F | \delta \eta_n | \, | H_n [h] |$.
The errors in endpoint masses and the Fourier tail are additional. This estimate permits frequency-dependent accuracy targets. A Call has faster-decaying payoff coefficients than a digital, so a transform accurate enough for the former may be insufficient for the latter.

Moment calculations supply independent checks. For $ j \ge 0 $, let $ m_j(s) $ denote the Galerkin coefficient vector for the $ j $th remaining occupation moment on survival, with $ s $ the elapsed time within a bucket. The zeroth vector $ m_0 $ represents the survival probability. For the higher moments
\begin{equation}\label{eq:moments}
\frac{\mathrm dm_j} {\mathrm ds} = - \Lambda_k m_j + j C_k m_{j-1}, \qquad j \ge 1.
\end{equation}
The zeroth moment satisfies $ m_0 ' = - \Lambda_k m_0 $. At the final time the zeroth vector is the projection of one and the higher vectors vanish. The same transfer matrices connect the moments across buckets. This provides first and second moments without numerical differentiation of oscillatory transforms.

\paragraph{Convergence checks.} The transform at $ \xi = 0 $ equals the survival probability from ordinary bucket propagation to $ 2 \times 10^{-14} $. Splitting every bucket into two identical halves changes the transform by $ 2 \times 10^{-15} $. With $ C = D $ the transform equals $ e^{\iu \xi T} \PP (\tau > T) $ to $ 6 \times 10^{-15} $, and with an empty corridor it equals $ \PP (\tau > T) $. The bounds $ | \Xi (\xi) | \le \Xi (0) $ and $ | \chi (\xi) | \le 1 $ hold at all 513 frequencies. The first moments of the inverted laws in \cref{tab:surface} agree with the Galerkin moment equations to $ 4 \times 10^{-7} $, and the retained first moment from these equations agrees with the running-reward recursion of the companion paper to $ 3 \times 10^{-15} $. With $ M = 48 $ and $ F = 128 $ the largest decrease of the reconstructed CDF is $ 5 \times 10^{-7} $ and the smallest density value is $ - 5 \times 10^{-4} $, near the endpoints. With $ M = 144 $ and $ F = 512 $ these become $ 8 \times 10^{-8} $ and $ - 10^{-4} $. For $ M = 48 $ with edge functions, the right side of the residual bound of \cref{sec:spectral} is 0.061, 0.067 and 0.109 at $ \xi = \pi, 16 \pi, 64 \pi $, while the $ \mathcal H_1 $-norm errors of the transformed solution at $ t = 0 $, measured against $ M = 192 $, are $ 8.1 \times 10^{-9} $, $ 1.7 \times 10^{-7} $ and $ 1.1 \times 10^{-6} $. The damped projection error of the terminal function contributes 0.032 to each bound. Integrated separately, the occupation and diffusion parts of the residual give 0.056 and 0.085 at $ \xi = \pi $, while the integrated norm of their sum is 0.029, so the edge functions cancel most of the jump of $ \PC w_M $. For the eigenfunction basis the bound is 0.13, 0.35 and 0.68, against $ \mathcal H_1 $-norm errors of $ 2.1 \times 10^{-5} $, $ 4.7 \times 10^{-5} $ and $ 1.4 \times 10^{-4} $.

\paragraph{Two-bucket experiment.} Doubling $ M $ changes no entry of \cref{tab:ordering} by more than $ 3 \times 10^{-7} $, and halving $ F $ by more than $ 3 \times 10^{-6} $. The largest change occurs for the LH digital. Paths that stay in the corridor during the low-volatility half accrue at least one half, so the law has a non-smooth point at $ a = 1/2 $, where the cosine expansion converges more slowly. Equation \eqref{eq:orderingmean} was evaluated by its double sine series with 2500 terms.

\begin{table}[!htb]
\centering
\small
\caption{Two-bucket experiment: further survival-contingent accrual Calls, capped coupons and CDF values, with $ M = 96 $ and $ F = 512 $.}
\label{tab:ordering2}
\begin{tabular}{
  l
  S[table-format=1.6]
  S[table-format=1.6]
  S[table-format=1.6]
}
\toprule
Quantity & {High then low} & {Low then high} & {Constant} \\
\midrule
Call, $K_A = 0.10$          & 0.198499 & 0.331050 & 0.240169 \\
Call, $K_A = 0.25$          & 0.107537 & 0.206772 & 0.133277 \\
Call, $K_A = 0.75$          & 0.002331 & 0.003776 & 0.001789 \\
Call, $K_A = 0.90$          & 0.000059 & 0.000080 & 0.000037 \\
Capped coupon, $c = 0.25$   & 0.175187 & 0.214399 & 0.194230 \\
Capped coupon, $c = 0.75$   & 0.280393 & 0.417395 & 0.325719 \\
CDF, $a = 0.10$             & 0.157692 & 0.026133 & 0.091483 \\
CDF, $a = 0.25$             & 0.439185 & 0.147545 & 0.307865 \\
CDF, $a = 0.50$             & 0.714586 & 0.499681 & 0.674044 \\
CDF, $a = 0.75$             & 0.872723 & 0.846624 & 0.878703 \\
\bottomrule
\end{tabular}

\end{table}

\Cref{tab:ordering2} extends \cref{tab:ordering} to further strikes, caps and values of the survival-contingent CDF $ \PP (\alpha_T \le a, \ \tau > T) $.

\begin{table}[!htb]
\centering
\small
\caption{Stress tests: survival-contingent accrual Call and digital with $ K_A = 0.5 $ from $ S_* = 100 $, $ F = 128 $. Basis change: $ M = 48 $ against $ M = 96 $. FD difference: transformed Crank--Nicolson with $ n = 400 $ and $ n_t = 6400 $ minus the spectral value.}
\label{tab:stress}
\resizebox{\linewidth}{!}{%
\begin{tabular}{lcccccc}
\toprule
Case & Call & Digital & \multicolumn{2}{c}{Basis change} & \multicolumn{2}{c}{FD difference} \\
\cmidrule(lr){4-5} \cmidrule(lr){6-7}
 & & & Call & Digital & Call & Digital \\
\midrule
Narrow corridor & 0.058784 & 0.341947 & \num{1.4e-10} & \num{3.1e-9} & \num{-6.6e-6} & \num{7.3e-8} \\
High contrast & 0.308730 & 0.781736 & \num{6.2e-8} & \num{9.1e-8} & \num{-5.6e-6} & \num{3.1e-5} \\
One-day first bucket & 0.234566 & 0.697892 & \num{8.1e-9} & \num{6.6e-9} & \num{-5.5e-6} & \num{1.4e-5} \\
Unequal buckets & 0.235231 & 0.698505 & \num{7.1e-9} & \num{7.3e-9} & \num{-5.5e-6} & \num{1.4e-5} \\
\bottomrule
\end{tabular}}
\end{table}

\paragraph{Stress tests.} \Cref{tab:stress} reports four variations of the surface experiment from $ S_* = 100 $: the narrow corridor $ (97, 103) $, a contrast obtained by multiplying the volatilities of alternate layers by 1.4 and 0.6, a first bucket of one day followed by eleven equal buckets, and six unequal buckets with edges $ 0, 0.02, 0.1, 0.25, 0.45, 0.7, 1 $. The basis change is below $ 10^{-7} $ in all cases. The differences to the transformed FD solver are largest for the high contrast. Doubling the FD time steps to 12800 reduces them by factors between 1.5 and 2 for the three variants of the surface, and leaves them unchanged for the narrow corridor, where the spatial grid dominates. The differences thus behave like FD discretization errors, although this test does not separate them completely from other sources.

\paragraph{Bucket vegas.} The Fr\'echet derivatives behind \cref{fig:vega} took 10 seconds per schedule for all twelve buckets, and central differences with a rebuilt basis took 45 seconds. With bumps of $ 10^{-2} $, $ 10^{-3} $ and $ 10^{-4} $ the largest discrepancies in the first and last buckets were $ 5.2 \times 10^{-6} $, $ 5.1 \times 10^{-8} $ and $ 1.5 \times 10^{-8} $, a quadratic decrease until rounding dominates. Splitting the two buckets of each schedule into twelve identical monthly buckets changes the prices by $ 2.2 \times 10^{-14} $.

\end{document}